# Analog Dispersion Engineering in THz Links Using 3D-Printed Curved Serpentine Waveguides

**Yasmine I. Abdelhak,[1] Babak Yahyapour,[2] Maksim Skorobogatiy,[2] and Hichem Guerboukha[1,*]**

*[1]School of Science and Engineering, University of Missouri-Kansas City, Kansas City, MO, USA*
*[2]Engineering Physics, Polytechnique Montreal, QC, Canada*
**Corresponding author: hichem.guerboukha@umkc.edu*

**Abstract:** Dispersion is a major limitation in broadband terahertz (THz) communication links, where frequency-dependent propagation delays can lead to pulse broadening and inter-symbol interference. Here, we investigate curvature as a geometric degree of freedom for engineering dispersion in parallel-plate waveguides. Using a finite-difference eigenmode model of a uniformly curved waveguide, we show that the curvature radius strongly influences the frequency dependence of the modal propagation constant, enabling a transition from the conventional negative group-velocity dispersion of a straight parallel-plate waveguide toward zero- and positive-dispersion regimes. Guided by this physical mechanism, we implement curved sections in compact serpentine waveguides fabricated using stereolithography 3D printing followed by metallization. Terahertz time-domain measurements reveal distinct negative, near-zero, and positive chirping behaviors depending on the curvature radius. These findings demonstrate the potential of curved waveguides for tailoring the dispersion of broadband THz signals and provide a practical route toward analog dispersion engineering in THz communication systems.

## 1. Introduction

Terahertz (THz) communication has attracted significant attention in recent years due to larger bandwidth offered by the THz spectral range (0.1-10THz) compared to microwaves (1-100GHz). This abundant bandwidth can accommodate high data rates to support a variety of applications, ranging from ultra-high-capacity backhaul links to data-center interconnects, sensing, and imaging [1-3]. To date, most experimental THz data links have demonstrated either long range/low-bandwidth [4] or short range/high-bandwidth [5] operations. One of the next frontiers is simultaneous long-range and high-bandwidth operation. Some examples where such systems are needed include satellite, airborne, or air-to-ground communications. For such applications, broadband signals (100s of Gbps) need to travel long distances (100s of km) through the atmosphere. Loss and dispersion management in atmospheric channels are the main challenges when broadband signals travel over long distances. While high losses can be mitigated using high-gain antennas and highly directional beams [6-8], dispersion poses a harder challenge especially for high bandwidth signals. Indeed, water molecules in air introduce strong phase distortion across large portions of the THz spectrum. This causes different wavelengths within a pulse to propagate at different velocities leading to time-domain spreading of data bits that can result in inter-symbol interference. This effectively reduces achievable data rates by factors of 3 or more [9–12] compared to what is achievable in vacuum. In contrast to lower frequencies, where digital signal processing (DSP) is typically used to compensate for phase distortions of the baseband signal, the large bandwidths of THz communications make such DSP-based solutions complex and impractical [13–16].

Therefore, alternative methods of compensating for phase distortion directly in the analog domain rather than digitally are required [13-15]. Analog dispersion engineering is emerging as a promising strategy for dispersion compensation in THz communication systems [16]. In free-space THz links, Strecker *et al.* demonstrated that atmospheric group velocity dispersion could be compensated using a series of stratified reflectors. The reflectors were designed to produce a frequency-dependent phase response able to cancel atmospheric dispersion [10–12]. Alternatively, THz waveguides offer a viable alternative as they provide long interaction lengths over which the dispersion can be engineered [17,18]. Ma *et al.* introduced a graded-index porous fiber in which the transverse refractive index profile was engineered to reduce dispersion while maintaining low transmission losses [19]. Fobbe *et al.* later proposed a hybrid dielectric-metal waveguide capable of tailoring the group velocity dispersion. This was achieved by incorporating a dielectric-metal section into a metal waveguide [20]. Ma *et al.* subsequently demonstrated a metallic two-wire waveguide in which the geometry of an inscribed Bragg grating was engineered to generate large negative group velocity dispersion [21]. More recently, Khan *et al.* introduced a compact birefringent THz grating for broadband dispersion compensation by exploiting engineered differential group delay between orthogonal polarization states [22].

In this paper, we introduce a new strategy for dispersion engineering based solely on waveguide geometry. Our approach is based on parallel plate waveguides that are widely popular in the THz range due to their low propagation losses, especially when operated using transverse electric (TE) modes i.e., modes that have zero electric field components in the longitudinal direction [25]. In our recent work, we showed that curving the two metallic plates to realize a conformal THz leaky-wave antenna changed the propagation constant of the guided mode [23]. This suggests that waveguide curvature itself can serve as an additional degree of freedom for controlling wave propagation. This observation naturally raises the question of whether waveguide curvature can be used to engineer higher-order propagation properties, in particular group-velocity dispersion (GVD).

Here, we show that reducing the radius of curvature of a parallel-plate waveguide (PPWG) changes the transverse field distribution, and can enable a transition from a negative to positive GVD. We first investigate this physical mechanism by developing a finite-difference numerical model of a uniformly curved PPWG. Based on these results, we then introduce the use of a serpentine waveguide consisting of successive curved sections with alternating bends, and we observe similar control over the GVD via full-wave electromagnetic simulations. Finally, we fabricate serpentine waveguides using stereolithography 3D printing followed by metallic coating, and we experimentally characterize their dispersive responses using THz time-domain spectroscopy.

The remainder of the paper is organized as follows. Section 2 introduces the theoretical framework for uniformly curved PPWGs and studies the influence of curvature on the modal field distribution, propagation constant, and GVD. Section 3 extends the analysis to serpentine waveguides. Section 4 presents the fabrication and experimental characterization of the proposed waveguides.

## 2. Curvature-Induced Dispersion in Parallel-Plate Waveguides

### 2.1 *Mathematical formulation of a uniformly curved PPWG*

A schematic of a uniformly curved PPWG is shown in Fig. 1(a). The structure consists of two concentric metallic plates separated by a constant distance $b$, with $R$ denoting the radius of curvature of the inner plate. Following [26], we use a curvilinear coordinate system to describe wave propagation along the curved waveguide. The longitudinal coordinate $s$ is defined as the arc length measured along the inner radius $R$. For a circular arc, the longitudinal coordinate $s$ is related to the angular coordinate $\theta$ by

$$s = R\theta \tag{1}$$

where $\theta$ (in radians) is the subtended angle by the arc length, and $R$. The transverse coordinate $x$ is defined as perpendicular to the propagation direction across the plate separation and measures the distance across the waveguide thickness. Consequently, the waveguide cross-section spans the interval $0 \leq x \leq b$, as illustrated in Fig. 1(b). The analysis focuses on the fundamental TE mode of the parallel-plate waveguide, in which the electric field is polarized perpendicular to the direction of propagation and parallel to the metallic plates. Under this approximation, the electric field component can be written as [26]

$$\mathbf{E}(x,s) = \hat{\boldsymbol{y}}E(x)e^{-\gamma s} \tag{2}$$

where $E(x)$ describes the transverse field distribution and

$$\gamma = \alpha + j\beta \tag{3}$$

is the complex propagation constant with $\beta$ representing the phase constant governing wave propagation and $\alpha$ accounting for the losses and attenuation along the curved waveguide. With this field representation, the modal propagation along the arc length $s$ can be described using the scalar Helmholtz equation:

$$\nabla^2\mathbf{E}(x,s) + n^2k_0^2\mathbf{E}(x,s) = 0 \tag{4}$$

where $k_0 = \omega/c$ is the free space wave number and $n$ is the refractive index of the medium between the plates. In the case of a curved geometry, the Laplace operator can be written in the polar form [26],

$$\nabla^2 = \frac{1}{r}\frac{\partial}{\partial r}\left(r\frac{\partial}{\partial r}\right) + \frac{1}{r^2}\frac{\partial^2}{\partial\theta^2} \tag{5}$$

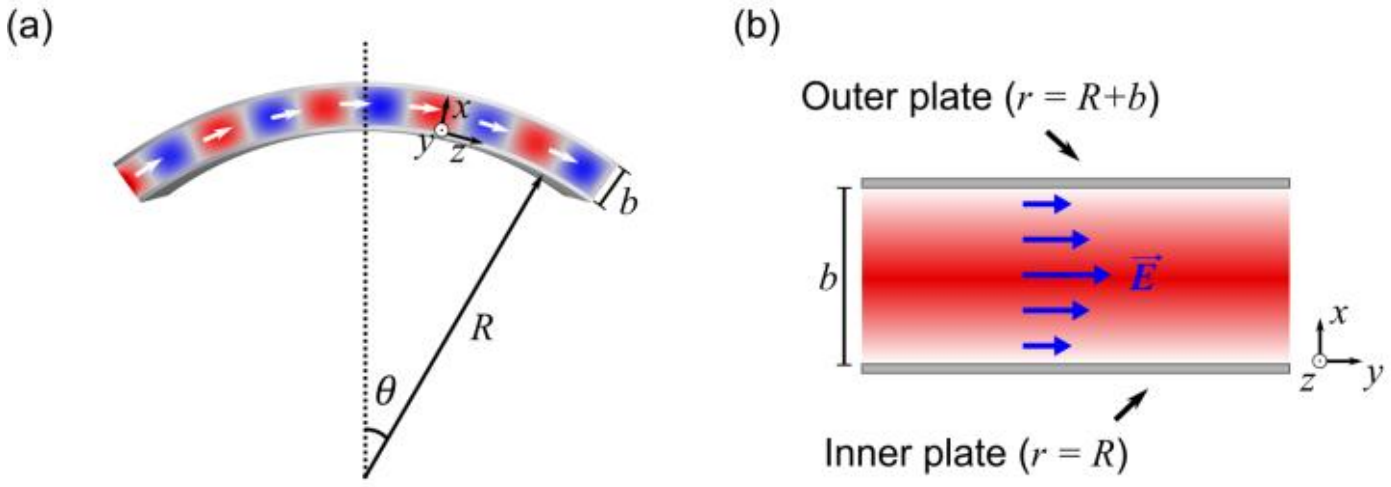

**Fig. 1.** Geometry and coordinate system of a uniformly curved PPWG. (a) Schematic of the curved structure consisting of two concentric metallic plates separated by a distance $b$, with curvature radius $R$ and angular coordinate $\theta$. (b) Definition of the transverse coordinate across the plate separation and the coordinate transformation used in the mathematical formulation.

Using the modal field in Eq. (2), the governing equation can then be written as:

$$\frac{\partial^2 E(x)}{\partial r^2} + \frac{1}{r}\frac{\partial E(x)}{\partial r} + n^2k_0^2E(x) = -\frac{R^2}{r^2}\gamma^2E(x) \tag{6}$$

To express the governing equation in terms of the transverse position across the waveguide, we introduce the coordinate transformation $r = x + R$, where $r$ is the radial distance measured from the center of curvature. Accordingly, $x = 0$ and $x = b$ correspond to the inner and outer metallic plates, respectively as illustrated in Fig. 1(b). Substituting this transformation into Eq. (6) and rearranging the resulting terms yields the following curvature-dependent wave equation:

$$\left[\left(1+\frac{x}{R}\right)^2\frac{d^2}{dx^2} + \left(\frac{1}{R}+\frac{x}{R^2}\right)\frac{d}{dx} + \left(1+\frac{x}{R}\right)^2 n^2k_0^2\right]E(x) = -\gamma^2E(x) \tag{7}$$

Eq. (7) describes the transverse modal field in a uniformly curved PPWG and incorporates the effect of the curvature radius $R$. In the limit of sufficiently small curvature ($R \to \infty$), the terms that depend on $R$ vanish, and the equation approaches the conventional eigenequation of a PPWG.

Since Eq. (7) does not admit a general analytical solution, it is solved numerically using a second-order central difference scheme with a discretization along $x$. Dividing the waveguide cross-section into $N$ points with uniform grid spacing $\Delta x$, the derivatives are approximated numerically as:

$$\frac{dE_i}{dx} \approx \frac{E_{i+1} - E_{i-1}}{2\Delta x}, \tag{8}$$

$$\frac{d^2E_i}{dx^2} \approx \frac{E_{i+1} - 2E_i + E_{i-1}}{\Delta x^2} \tag{9}$$

Substituting the finite difference derivatives into Eq. (7) yields a tridiagonal matrix eigenvalue problem of the form [24]:

$$[A]\{E\} = -\gamma^2\{E\} \tag{10}$$

where the eigenvector $\{E\}$ is the vector of electric field amplitudes at the internal grid points and $[A]$ is a sparse characteristic matrix representing the discretized differential operator that assembled as follows:

$$\begin{aligned}
E_i &\left\{-\frac{2}{\Delta x^2}\left(1 + \frac{i\Delta x}{R}\right)^2 + n^2k_0^2\left(1 + \frac{i\Delta x}{R}\right)^2\right\} \\
&+ E_{i-1}\left\{\frac{1}{\Delta x^2}\left(1 + \frac{i\Delta x}{R}\right)^2 - \frac{1}{R}\left(1 + \frac{i\Delta x}{R}\right)\frac{1}{2\Delta x}\right\} \\
&+ E_{i+1}\left\{\frac{1}{\Delta x^2}\left(1 + \frac{i\Delta x}{R}\right)^2 + \frac{1}{R}\left(1 + \frac{i\Delta x}{R}\right)\frac{1}{2\Delta x}\right\}
\end{aligned} \tag{11}$$

The first, second, and third terms in Eq. (11) correspond to the main diagonal, lower diagonal, and upper diagonal of the characteristic matrix, respectively. At the boundaries, we impose perfect electric conductor (PEC) boundary conditions, such that $\{E(0)\} = \{E(b)\} = 0$. This boundary condition is consistent with the polarization direction of the electric field in the TE-like mode [25,26]. Besides the transverse modal field distributions, solving the system in Eq. (10) yields the eigenvalue $-\gamma^2$ and the corresponding $\beta$ of the uniformly curved waveguide [27,28]. These quantities are then used to study the influence of curvature on the propagation properties in the next section.

### 2.2 Curvature-dependent modal propagation and dispersion

In this section, we study the influence of curvature on the modal field distribution, propagation constant, and group-velocity dispersion of a uniformly curved PPWG. The waveguide is assumed to be filled with air ($n = 1$), confined between two metallic plates (PEC boundary conditions), and separated by $b = 1\,mm$. Using standard eigensolvers, we solve for the eigenvectors and eigenvalues of the system in Eq. (10). Specifically, the electric field distributions are obtained from the eigenvectors, while the propagation constant $\beta$ and losses $\alpha$ are derived from the complex eigenvalues.

Fig. 2(a) shows the normalized transverse electric-field profiles of the fundamental TE-like mode for different curvature and frequencies. In the limit of a very large radii, the field is mostly symmetric with a maximum amplitude in the waveguide’s center. This result matches the expected sinusoidal shape of the fundamental TE mode in a straight PPWG. However, as the curvature increases ($R$ reduces), the field distribution becomes increasingly asymmetric. This can be clearly seen for a radius of 0.1 mm, where the field is noticeably shifted toward the outer wall of the curved waveguide, top plate in Fig. 1(a). This occurs due to the curvature-dependent terms in Eq. (7), particularly the terms proportional to $x/R$ and $x^2/R^2$. These terms effectively break the symmetry in the equation pushing the field towards the outer bend. Indeed, in the limit of strong curvature ($R \ll b$), the terms in $R^{-2}$ effectively dominate the other terms such that the equation can be reduced to the Bessel equation used to describe whispering-gallery modes in single curved reflective surfaces [29,30]. However, as the radius increases, their contribution rapidly diminishes because they scale inversely with $R$, and the field gradually approaches that of a straight PPWG.

The effect of frequency can also be seen in Fig. 2(a). As the frequency increases from 200 GHz to 280 GHz, the field distribution again shows an increased asymmetry and displacement and displacement toward the outer side of the bend (e.g., compare blue curved in the top and bottom panels of Fig. 2a). This behavior arises from the frequency dependence of the propagation constant through the free-space wavenumber $k_0 = \omega/c$, where

$$\beta(\omega) = n_{\mathrm{eff}}(\omega)k_0 \tag{12}$$

In Eq. (7), $k_0$ multiplies the curvature terms $x/R$ and $x^2/R^2$, making their relative contribution stronger at higher frequencies. As a result, higher frequencies are more sensitive to curvature, causing a more pronounced redistribution of the electromagnetic energy across the waveguide cross-section. Particularly, the combined effect of high frequency and small curvature produces the most distorted field profiles, as can be seen in the blue curve in the bottom panel of Fig. 2(a).

The influence of curvature on the propagation constant is shown in Fig. 2(b), where $\beta$ is plotted as a function of curvature radii for selected frequency. For all frequencies, $\beta$ decreases as the curvature radius increases, eventually approaching the PPWG limit. Conversely, for a fixed curvature, $\beta$ increases with frequency and this increase is more pronounced for tighter curvature (smaller radii), as shown in Fig. 2(c). This highlights the strong impact of curvature on the effective refractive index seen by the mode and hence the mode confinement [23]. These results are consistent with the changes in the transverse field distribution observed in Fig. 2(a).

We now examine the effect of curvature on the dispersion characteristics of the curved waveguide. As seen above, curvature significantly influences the propagation constant $\beta$. We therefore expect to also see a change in higher-order dispersion characteristics, especially GVD.

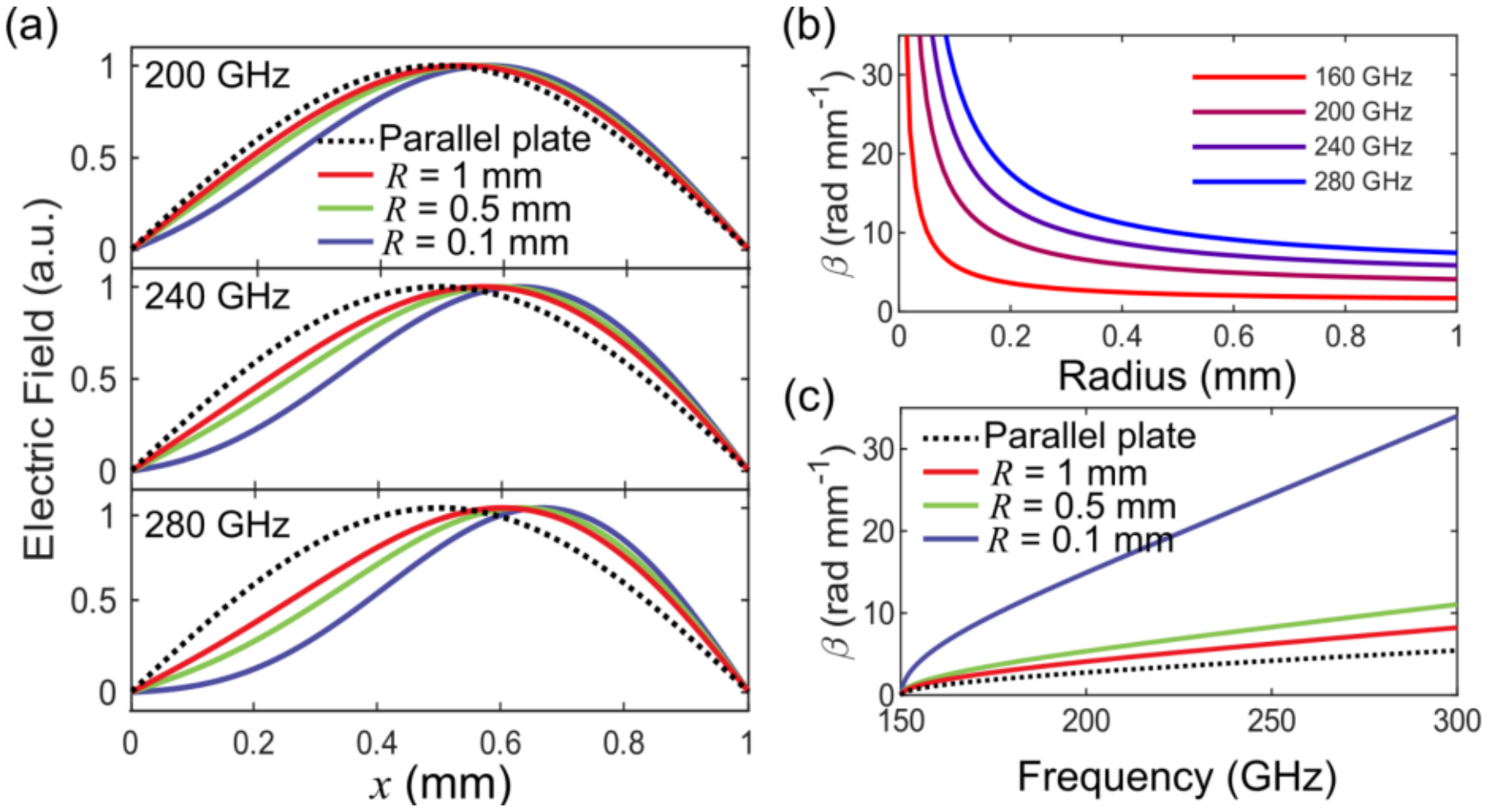

**Fig. 2.** Curvature-dependent modal characteristics of a uniformly curved PPWG. (a) Normalized transverse electric-field distributions of the fundamental TE-like mode for different curvature radii at selected frequencies. (b) Variation of the propagation constant $\beta$ with curvature radius at selected frequencies. (c) Frequency dependence of the propagation constant for different curvature radii, compared with the straight PPWG.

In general, dispersion is a consequence of the non-linear frequency dependence of $\beta$. In waveguides, the propagation constant depends on both the material properties and the waveguide geometry and can be expressed using the effective refractive index $n_{\text{eff}}$ (see Eq. (12)). Since $n_{\text{eff}}$ generally varies with frequency (see Eq. (12)), different spectral components are expected to propagate at different group velocities, leading to a temporal distortion of the propagating pulses.

Dispersion effects are typically analyzed by expanding the propagation constant in a Taylor series around a central frequency $\omega_0$, generally seen as the carrier frequency [31]:

$$\beta(\omega) = \beta_0 + \frac{d\beta}{d\omega}(\omega - \omega_0) + \frac{1}{2}\frac{d^2\beta}{d\omega^2}(\omega - \omega_0)^2 + \cdots \tag{13}$$

In this expansion, $\beta_0 = \beta(\omega_0)$ represents the propagation constant evaluated at the carrier frequency, while the first-order derivative determines the inverse group velocity of the propagating wave. The second-order derivative term represents the GVD and quantifies the rate at which the group velocity varies with frequency. GVD plays a critical role in determining the temporal evolution of broadband pulses [31]. The GVD parameter is therefore defined as

$$\text{GVD} = \frac{d^2\beta}{d\omega^2} \tag{14}$$

A positive value of GVD indicates that higher-frequency components propagate more slowly than lower-frequency components, whereas a negative value corresponds to the opposite behavior.

As discussed above, curvature in the waveguide has an important effect on the propagation constant $\beta$, therefore, we also expect it to affect the GVD. Fig. 3(a) shows how GVD varies as a function of frequency for different curvature radii (color lines), together with the corresponding result for a straight PPWG (dashed line). These curves confirm that curvature can significantly modify both the magnitude and sign of GVD. For larger radii, the GVD remains negative and approaches the straight PPWG response. In contrast, the waveguide with $R = 0.1$ mm exhibits a transition from negative to positive GVD at approximately 237 GHz. This result contrasts with GVD in a straight PPWG, where the GVD always stays negative [25].

Fig. 3(b) shows the variation of GVD as a function of the curvature radius at selected frequencies. In all cases, the GVD decreases monotonically with increasing radius, and asymptotically approaches the straight PPWG value. Notably, each curve shows a zero-dispersion value at different frequencies for different curvature radii: 0.1 mm at 240 GHz, 0.2 mm at 260 GHz, and 0.35 mm at 280 GHz. This demonstrates that it is possible to achieve a zero-dispersion operation at a target frequency by a proper choice of the radius of curvature.

Fig. 3(c) shows the required radius of curvature to achieve zero dispersion as a function of frequency. As can be seen, as the frequency increases, so does the required curvature radius for zero-dispersion operation. This behavior can be intuitively understood by examining the curvature-dependent terms in Eq. (7). Since these terms scale with $k_0^2$, their contribution becomes more important with frequency. To compensate, the radius of curvature, which appears in the denominator, must be also increased, thus enabling zero GVD to be achieved at higher frequencies by choosing higher radii of curvature.

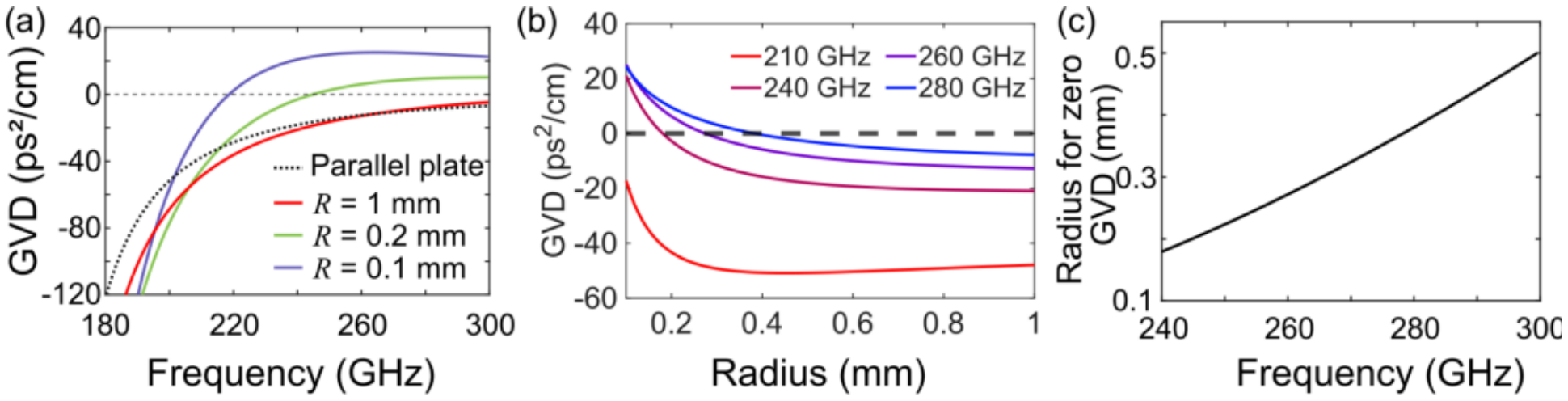

**Fig. 3.** (a) Curvature-dependent GVD of a uniformly curved PPWG. (a) Frequency dependence of GVD for different curvature radii compared with the straight PPWG. (b) Variation of GVD with curvature radius at selected frequencies. The dashed line indicates zero GVD. (c) Curvature radius required to achieve zero GVD as a function of operating frequency. Results are obtained using the finite-difference eigenmode model.

## 3. Serpentine Waveguides

### *3.1 Dispersion characteristics in serpentine geometry*

Building on the previous results on the effect of curvature on wave propagation, we now introduce a serpentine waveguide geometry to effectively exploit this effect over an extended propagation length (see Fig. 4). The structure consists of successive curved sections with alternating bends, keeping the plate separation $\boldsymbol{b}$ constant while the radius $\boldsymbol{R}$ determines the curvature of the inner bends.

The finite-difference model developed in Section 2 is not directly applicable to the serpentine structure because it does not account for the transitions between the adjacent bends that preserve the direction of curvature. Therefore, we build a full-wave simulation through COMSOL Multiphysics to consider these transitions properly. The dispersion characteristics are obtained from the complex transmission coefficient $S_{21}(\omega) = |S_{21}(\omega)|e^{i\phi(\omega)}$.

To obtain a smooth representation of the simulated phase, we fit the phase $\phi(\omega)$ using the following functional form:

$$\phi_{\text{fit}}(\omega) = -L_{\text{ref}}\,\beta_{\text{PPWG}}(\omega) + Q_p(\omega) \tag{15}$$

where $\beta_{\text{PPWG}} = \sqrt{(\omega/c)^2 - (\pi/b)^2}$ is the propagation constant of the fundamental $\text{TE}_1$ mode in a straight PPWG. $L_{\text{ref}}$ is a reference propagation length measured along the centerline of the serpentine waveguide. $Q_p(\omega)$ is a polynomial of degree $p$ fitted to the phase difference between the serpentine waveguide and the analytical reference. In the following results, we select a third-order polynomial. In other words, we consider the phase accumulated through a straight PPWG as a reference and describe the additional phase contributions introduced by the serpentine geometry as a polynomial correction. This approach is necessary for the evaluation of the GVD, as taking directly the second-order derivative of the simulated phase can amplify small numerical errors. The corresponding group delay and GVD are then calculated respectively as

$$\tau_g(\omega) = -\frac{d\phi_{\text{fit}}}{d\omega} \tag{16}$$

and

$$\text{GVD}(\omega) = \frac{1}{2\pi RN}\frac{d\tau_g}{d\omega} = -\frac{1}{2\pi RN}\frac{d^2\phi_{\text{fit}}}{d\omega^2} \tag{17}$$

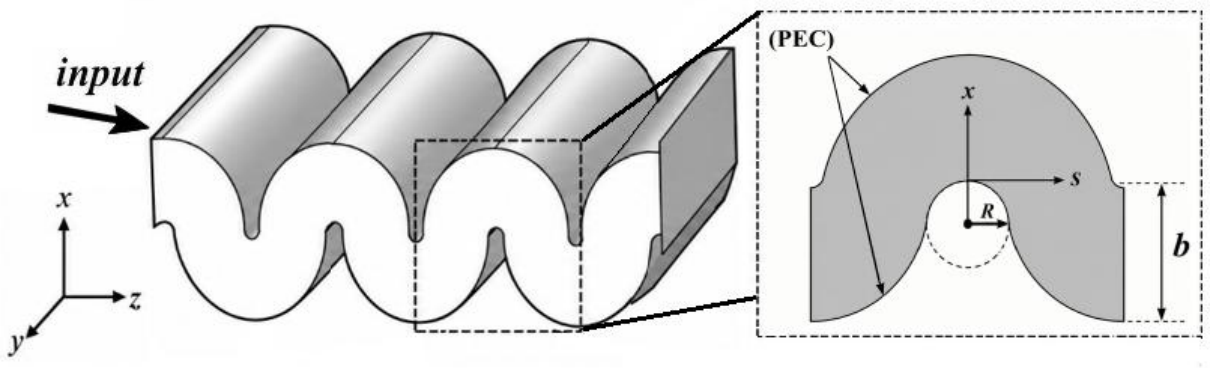

**Fig. 4.** 3D schematic of the proposed serpentine waveguide where $b$ is the separation distance between the parallel plates and $R$ is the curvature radius of the inner plate.

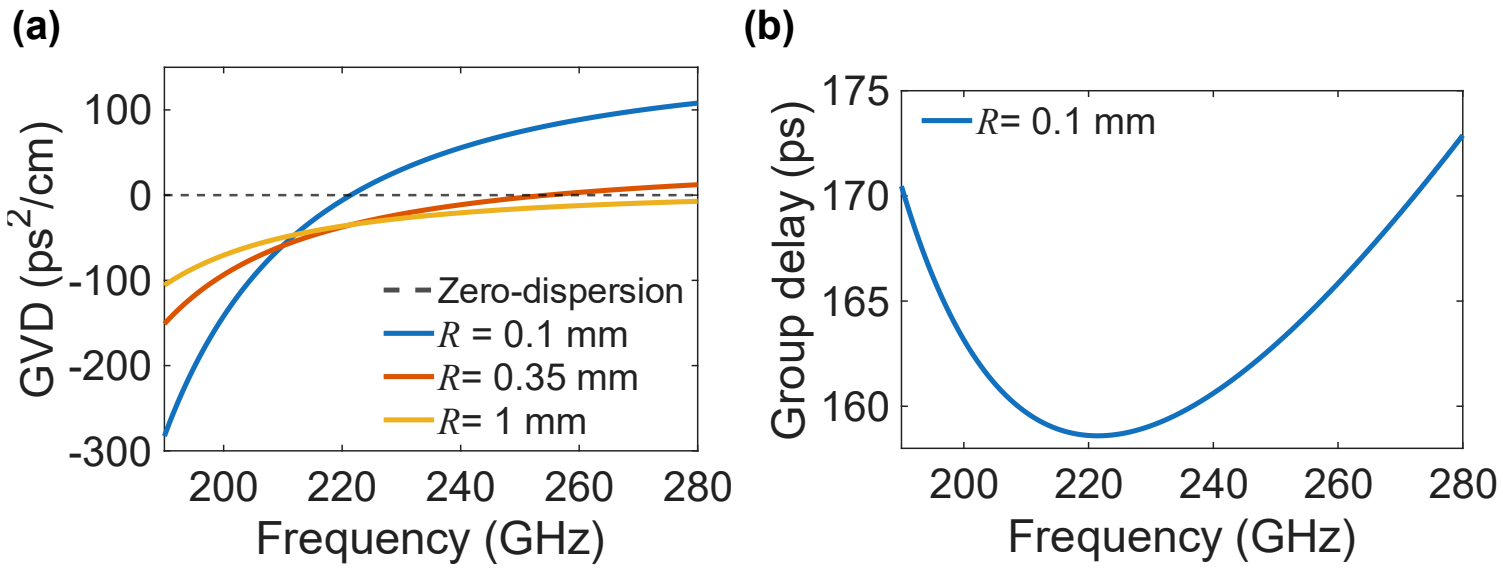

**Fig. 5.** Simulated dispersion characteristics of serpentine waveguides. (a) Frequency-dependent GVD for curvature radii of $R = 0.1$ mm and $R = 1\ mm$. The dashed line indicates zero GVD. (b) Corresponding group delay for $R = 0.1$ mm, showing the minimum associated with the zero-GVD condition. Results are obtained from the fitted transmission phase of the full-wave finite-element simulations in Eq. (15) where the polynomial is of order 3.

where $N$ is the number of serpentine periods in the simulations. Fig. 5(a) presents the calculated GVD of the serpentine waveguides with curvature radii of $R = 0.1$ mm, $R = 0.35$ mm and $R = 1$ mm. The results show that curvature control over dispersion is preserved in the serpentine geometry, despite the successive reversals of the direction of curvature. As before, reducing the curvature radius allows us to modify not only the magnitude but also the sign of the GVD. To illustrate this transition in sign, consider the group delay behavior shown in Fig. 5(b). The group delay initially decreases with frequency, reaches a minimum near 221 GHz, and then increases at higher frequencies. This minimum corresponds to the zero-GVD condition observed in Fig. 5(a), where the frequency derivative of group dispersion changes sign. Below this frequency, the negative slope indicates that higher-frequency components experience smaller propagation delays. Above the minimum, the positive slope indicates that higher-frequency components experience larger delays.

To further illustrate the effect of curvature on the propagation of broadband THz pulses, we simulate in Fig. 6 time-domain responses of the serpentine waveguide and a PPWG of the same propagation length. Both waveguide structures are excited by a Gaussian THz pulse:

$$E_{in}(t) = E_0 \exp\left[-\frac{(t - t_0)^2}{2\sigma_t^2}\right] \cos(2\pi f_0 t) \tag{18}$$

where $E_0$ is the peak electric field, $f_0$ is the carrier frequency, $\sigma_t$ determines the temporal width of the pulse, and $t_0$ is used to translate the Gaussian pulse in time domain. In our simulations, we used a carrier frequency of 280 GHz, with $t_0 = 36$ ps, and $\sigma_t = 3.54$ ps, corresponding to a spectral bandwidth (full width at half maximum) of 75 GHz. As shown in Fig. 6(a), the propagated pulses exhibit temporal broadening and a reduction in peak amplitude compared with the input pulse. However, distinct temporal responses are observed for the two waveguide structures due to their different dispersion characteristics.

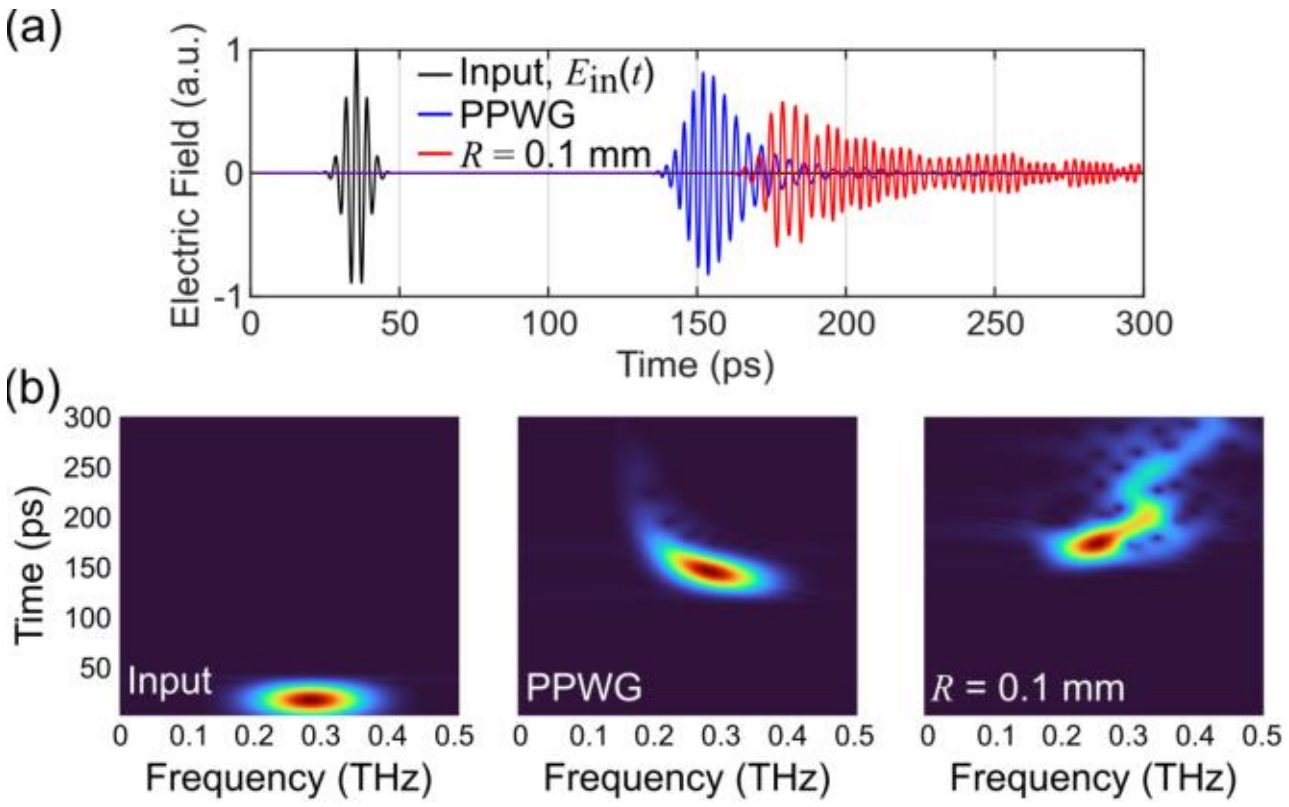

**Fig. 6.** (a) Time-domain electric field of the input Gaussian-modulated THz pulse and the corresponding propagated pulses through a conventional PPWG and a serpentine WG with ($R = 0.1$ mm) of equal propagation length. (b) Corresponding time-frequency spectrograms obtained using a short-time Fourier transform. The opposite slopes observed in the spectrograms illustrate the opposite dispersion characteristics in the two waveguide structures.

To better visualize the dispersive effects of the two waveguides, Fig. 6(b) shows the corresponding time-frequency spectrograms. In the input pulse, all the frequency components of the input pulse are centered around the same time (i.e., the pulse is unchirped). After propagation through the PPWG, the spectrogram shows a negative slope, indicating that higher frequency components arrive earlier than the lower ones, which is consistent with the negative GVD of PPWGs. In contrast, for the serpentine waveguide with $R = 0.1$ mm, the slope is positive, which indicates a reversal of the chirp and a positive GVD.

These results demonstrate that the dispersion characteristics of a complete serpentine waveguide can be controlled through its curvature radius. Although the serpentine geometry differs from the uniformly curved waveguide analyzed in Section 2, the numerical results preserve the main dispersion-control behavior, particularly the transition between negative and positive GVD at smaller curvature radii. This provides the basis for investigating the influence of curvature on waveguide propagation losses and for the experimental characterization presented in the following sections.

### *3.2 Propagation losses in serpentine waveguide*

Although reducing the curvature radius enables greater control over the waveguide dispersion, it may also affect the propagation losses. To investigate this effect, we analyze the serpentine waveguides using impedance boundary conditions at the metallic surfaces. The surface impedance is defined over the operating frequency range using

$$Z_s = (1 + i)\sqrt{\frac{\omega\mu_0}{2\sigma}} \tag{19}$$

where $\sigma$ is the DC conductivity of the metal and $\mu_0$ is the permeability of free space [32]. A conductivity of $\sigma = 4 \times 10^7$ S/m is assumed, representative of metallic coatings obtained through wet-chemistry deposition techniques as we will experimentally do below [33]. For comparison between waveguides with different curvature radii, the propagation losses are expressed per unit centerline length.

The propagation losses as a function of frequency for different curvature radii are shown in Fig. 7. The results show that losses increase as the radius of curvature decreases. A similar behavior is well known in conventional dielectric optical fibers [34], although the underlying physical mechanism is different. While bending losses in dielectric fibers arise from radiation escaping the waveguide, here the increase in propagation losses can be attributed to a different physical mechanism. As the curvature radius decreases, the electric field becomes increasingly confined toward the outer side of the bend. This redistribution of the propagating field can increase the surface currents at the outer metallic plate and, consequently, the power dissipated through ohmic losses.

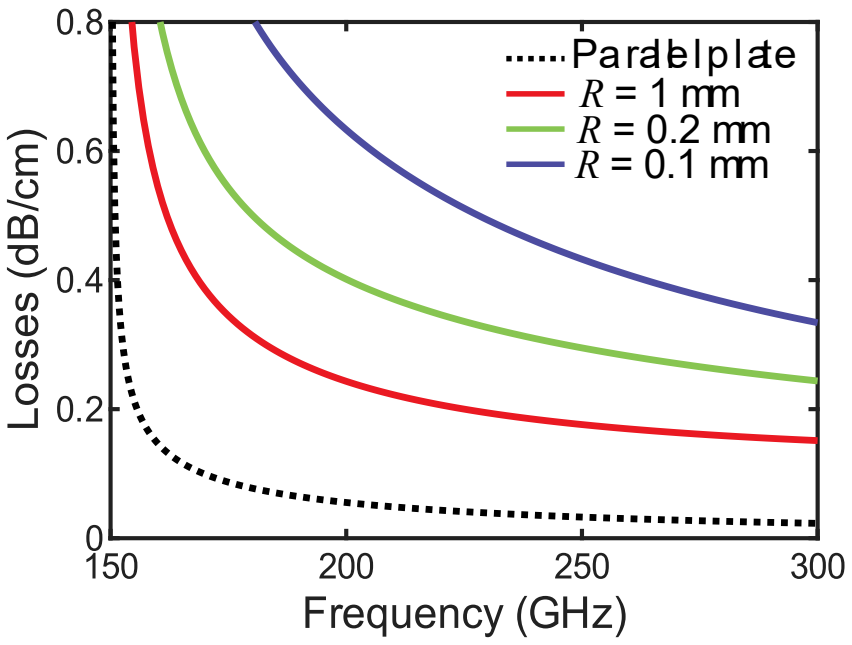

**Fig. 7.** Frequency-dependent propagation losses of serpentine waveguides for different radii, $R$, versus the losses of PPWG ($R = \infty$) represented in a dashed black line.

## 4. Experimental Demonstration

To validate the theoretical predictions and numerical results presented in Sections 2 and 3, we perform experimental measurements of fabricated serpentine waveguides. The objective is to demonstrate the ability to engineer the GVD through curvature control and to experimentally observe regimes of positive, negative, and near-zero dispersion. The serpentine waveguides are fabricated using a stereolithography (SLA) 3D printer (Asiga® Freeform PRO2), which provides an XY-axis resolution of 50 µm for high precision fabrication of intricate parts [35,36]. After printing, the samples are placed in a curing station for 10 minutes, where they are exposed to ultraviolet (UV) light to complete the curing process. Finally, a thin layer of silver is deposited onto the surface of the samples using a method known as silver mirror deposition [37,38]. Fig. 8(a) and Fig. 8(b) present a representative serpentine waveguide sample before and after the metallization process with silver, respectively. We fabricated two serpentine waveguides with curvature radius of 0.1 mm and 0.35 mm to target, respectively, positive dispersion and zero-dispersion (around 260 GHz). For comparison, a straight PPWG was also fabricated using the same technique to provide a negative dispersion reference. All waveguides were designed to have the same propagation length, which would ensure a fair comparison when observing their dispersion effect on the propagating pulses.

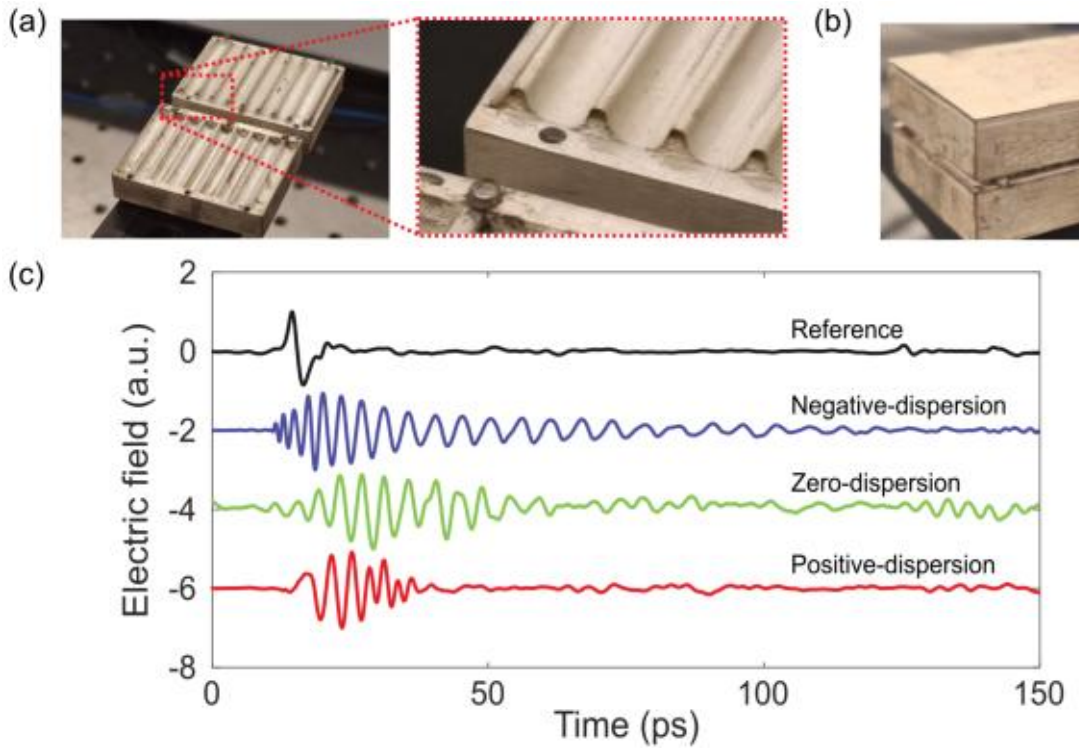

**Fig. 8.** (a) Fabricated samples of a serpentine waveguide with $R = 0.35$ mm (a) before assembly, with a magnified view of the curved metallic surface, and (b) after assembly. (c) Measured THz time-domain signals for the reference pulse and serpentine waveguides exhibiting negative, near-zero, and positive dispersion characteristics. The traces are vertically offset for clarity.

The fabricated samples are characterized using a terahertz time-domain spectroscopy (TDS) system [39]. In such system, ultrafast optical pulses excite a photoconductive antenna that generates a short THz pulse, which propagates through the system and is subsequently detected by a second antenna. Then, a temporal waveform of the THz signal is obtained by scanning an optical delay line to enable reconstruction of both the amplitude and phase of the electric field in time domain [40]. Broadband THz pulses are launched into the waveguides that are positioned between the transmitter and receiver. In addition, two pairs of focusing lenses are used to collimate and refocus the THz beam for efficient coupling into and out of the structure. This configuration allows measurement of the transmitted time-domain signal, from which the spectral response and dispersion characteristics of the waveguide can be extracted.

Fig. 8(c) presents measured time-domain THz signals. The reference signal corresponds to the directly transmitted THz pulse i.e., without the presence of a waveguide. As can be seen, the pulse remains relatively short and is minimally distorted. In contrast, after propagating through the waveguide structures, the transmitted pulses are temporally broadened and distorted. The pulse transmitted through the PPWG (red curve) exhibits the characteristic response of a negatively dispersive waveguide. The pulse looks visibly negatively chirped, i.e., high frequencies (shorter wavelengths) arrive earlier than lower frequencies (longer wavelengths). This behavior serves as the baseline that the proposed serpentine waveguides are designed to modify. In the near-zero-dispersion serpentine waveguide, the pulse envelope is preserved more effectively, which can be seen as a reduced temporal spreading. In contrast, the positive-dispersion serpentine waveguide produces a positive chirp, where low frequencies (longer wavelengths) arrive earlier than higher frequencies (shorter wavelengths).

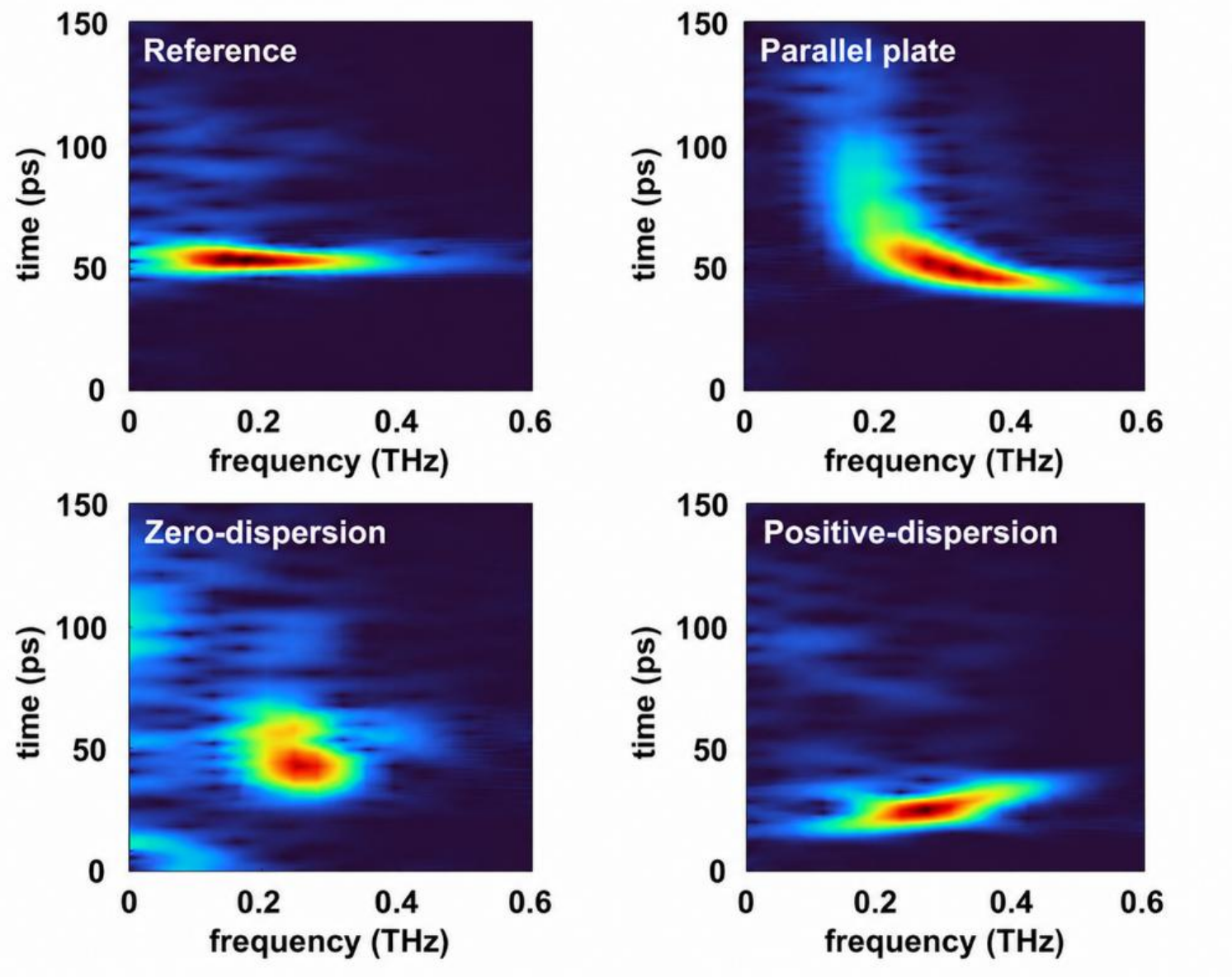

**Fig. 9.** Experimental time-frequency spectrograms of the measured THz signals for the reference pulse and the serpentine waveguides exhibiting negative, near-zero, and positive dispersion characteristics.

Similar to the numerical results presented in Fig. 6(b), Fig. 9 presents the time–frequency spectrograms corresponding to the time-domain THz signals shown in Fig. 8(c). The spectrograms were obtained using the short-time Fourier transform on the experimental time-domain traces. This allows us to visualize the evolution of the spectral components as a function of time. In the reference spectrogram, a horizontal distribution centered around the main pulse arrival time can be observed. This behavior is characteristic of dispersion-free propagation through air, where the different frequency components propagate simultaneously, and therefore arrive at the same time. In contrast, the negative-dispersion waveguide has a negative slope in the spectrogram: higher-frequency components arrive earlier in time compared with lower-frequency components. For its part, the zero-dispersion spectrogram is more localized in space-time, a behavior consistent with the near-zero GVD condition predicted numerically. On the other hand, the positive-dispersion waveguide shows a positive slope in the spectrogram, with higher-frequency components arriving later than the lower-frequency components.

The agreement between the numerical (Fig. 6(b)) and experimental (Fig. 9) spectrograms further confirm that it is possible to tailor the sign and magnitude of the GVD experienced by broadband THz pulses.

## 5. Conclusion

In conclusion, we have demonstrated an approach for engineering group-velocity dispersion by controlling curvature of a serpentine parallel plate waveguide. We theoretically and experimentally showed that changing the curvature radius can affect the dispersion relation and, consequently, group velocity dispersion. We also showed that GVD can be tuned from negative to positive values by changing the curvature radius. To experimentally validate this concept, two serpentine waveguides with radii of $R = 0.1$ mm and $R = 0.35$ mm were made using stereolithography 3D printing and wet chemistry silver plating. The $R = 0.1$ mm waveguide showed positive dispersion over a broad frequency range from 221 GHz to 300 GHz, while the second waveguide achieved a near-zero dispersion at 257 GHz. Time-domain measurements and spectrogram analysis are in agreement with the theoretical predictions. These results establish waveguide curvature as a simple and effective approach for controlling THz dispersion in serpentine waveguides. More broadly, it provides a route towards analog dispersion compensation of broadband THz links.

**Data Availability Statement:** The data that supports the findings of this study are available from the corresponding author upon reasonable request.

**Funding:** This work is supported by the US National Science Foundation (CNS-2402784), and the Canada’s Natural Sciences and Engineering Research Council, Discovery Grant.